\documentclass[journal]{IEEEtran}
\IEEEoverridecommandlockouts
\usepackage{cite}
\usepackage{amsmath,amssymb,amsfonts,upgreek}
\usepackage{algorithmic}
\usepackage{textcomp}
\usepackage{xcolor}
\usepackage{cite}
\usepackage{url}
\usepackage{amsfonts}
\usepackage{amssymb}
\usepackage{mathrsfs}
\usepackage{euscript}
\usepackage{graphicx}
\usepackage{multirow}
\usepackage{algorithm}
\usepackage{algorithmic}
\usepackage{changepage}
\usepackage{color}
\usepackage{silence}
\usepackage{caption}
\usepackage{subcaption}
\usepackage{todonotes}
\usepackage{scalerel}
\usepackage{tikz}
\usepackage{pgfplots} \usepgfplotslibrary{groupplots} \pgfplotsset{compat=1.18}
\usetikzlibrary{svg.path}
\usepackage{balance}
\usepackage{svg}
\usetikzlibrary{fit, positioning, shapes.geometric, fit, arrows.meta, calc, backgrounds}
\usepackage{pgfplots}
\pgfplotsset{compat=1.18}
\usetikzlibrary{patterns}

\definecolor{darkgreen}{rgb}{0, 0.5, 0} %
\definecolor{lightpurple}{rgb}{0.7, 0.4, 1} %
\definecolor{orcidlogocol}{HTML}{A6CE39}
\tikzset{
orcidlogo/.pic={
\fill[orcidlogocol] svg{M256,128c0,70.7-57.3,128-128,128C57.3,256,0,198.7,0,128C0,57.3,57.3,0,128,0C198.7,0,256,57.3,256,128z};
\fill[white] svg{M86.3,186.2H70.9V79.1h15.4v48.4V186.2z}
svg{M108.9,79.1h41.6c39.6,0,57,28.3,57,53.6c0,27.5-21.5,53.6-56.8,53.6h-41.8V79.1z M124.3,172.4h24.5c34.9,0,42.9-26.5,42.9-39.7c0-21.5-13.7-39.7-43.7-39.7h-23.7V172.4z}
svg{M88.7,56.8c0,5.5-4.5,10.1-10.1,10.1c-5.6,0-10.1-4.6-10.1-10.1c0-5.6,4.5-10.1,10.1-10.1C84.2,46.7,88.7,51.3,88.7,56.8z};
}
}
\newcommand\orcidicon[1]{\href{https://orcid.org/#1}{\mbox{\scalerel*{
\begin{tikzpicture}[yscale=-1,transform shape]
\pic{orcidlogo};
\end{tikzpicture}
}{|}}}}
\usepackage[colorlinks=true,linkcolor=blue,citecolor=blue,urlcolor=blue]{hyperref}

\usepackage[most]{tcolorbox}

\usepackage{bm}
\usetikzlibrary{spy, decorations.pathmorphing, shapes}
\usepgfplotslibrary{colormaps}

\newcommand{\ve}[1]{\mathbf{#1}}
\definecolor{cBlind}{RGB}{100,100,100}
\definecolor{cDetect}{RGB}{0,158,115}
\definecolor{cPass}{RGB}{204,121,167}
\definecolor{cGated}{RGB}{0,114,178}
\definecolor{cAgent}{RGB}{213,94,0}
\definecolor{cRules}{RGB}{230,159,0}
\definecolor{cNoM}{RGB}{86,180,233}
\pgfplotsset{
  every axis/.append style={font=\scriptsize, label style={font=\scriptsize},
    tick label style={font=\scriptsize}, legend style={font=\scriptsize},
    grid style={black!12}, major grid style={black!12}},
  mBlind/.style={cBlind, thick, mark=square, mark size=1.4pt, mark options={solid}},
  mDetect/.style={cDetect, thick, mark=triangle, mark size=1.8pt, mark options={solid}},
  mPass/.style={cPass, thick, mark=diamond, mark size=1.8pt, mark options={solid}},
  mGated/.style={cGated, thick, mark=pentagon, mark size=1.6pt, mark options={solid}},
  mAgent/.style={cAgent, very thick, mark=*, mark size=1.3pt, mark options={solid}},
  mRules/.style={cRules, thick, densely dashed, mark=o, mark size=1.4pt, mark options={solid}},
  mNoM/.style={cNoM, thick, densely dotted, mark=x, mark size=1.8pt, mark options={solid}},
  mNoC/.style={black, thick, densely dashed, mark=square*, mark size=1.1pt, mark options={solid}},
  mHull/.style={black!70, thick, densely dotted, mark=none},
  mFixed/.style={black!55, thick, dash dot, mark=triangle*, mark size=1.5pt, mark options={solid, rotate=180}},
  lowpdr/.style={only marks, mark=o, mark size=2.4pt, red!75!black, line width=0.5pt, unbounded coords=discard},
  ebar/.style={error bars/.cd, y dir=both, y explicit, error bar style={line width=0.4pt, solid},
    error mark options={rotate=90, mark size=1pt}},
}

\begin{document}

\author{
$\text{Mostafa Darabi}^{\orcidicon{0000-0003-4194-3307}}$,\ \IEEEmembership{Member, IEEE}, $\text{Jalal Jalali}^{\orcidicon{0000-0002-3609-6775}}$,\ \IEEEmembership{Member, IEEE},
\text{and}\
$\text{Adnan Shahid}^{\orcidicon{0000-0003-1943-6261}}$,\ 
\IEEEmembership{Senior Member, IEEE}.
\thanks{Mostafa Darabi and Jalal Jalali are with the Wireless Communication Research Group, JuliaSpace LLC, Chicago, IL, USA (e-mail: \{\href{mailto:josh@juliaspace.com}{\texttt{josh}}, \href{mailto:mosi@juliaspace.com}{\texttt{mosi}}\}\texttt{@juliaspace.com}). Both authors contributed equally to this work. 
Adnan Shahid is with IDLab, Department
of Information Technology, Ghent University–imec, 9052 Ghent,
Belgium (e-mail:
\{\href{mailto:adnan.shahid@ugent.be}{\texttt{adnan.shahid@ugent.be}}). 
An interactive simulator, all simulation results, and the code to reproduce them are available at \href{https://atlassat.github.io}{\texttt{https://atlassat.github.io}}.
(\textit{Corresponding author: Mostafa Darabi.})}
}

\title{\huge ATLAS: Per-Terminal Agentic Uplink Scheduling for LEO Direct-to-Satellite IoT}

\maketitle

\bstctlcite{IEEEexample:BSTcontrol}
\begin{abstract}
Energy-efficient uplink access in direct-to-satellite Internet of Things networks depends on satellite visibility, terminal mobility, and blockage. This letter proposes ATLAS, an agentic dual-loop controller that adapts uplink access to individual terminals. Using a predictive world model that combines orbital geometry with plausible terminal trajectories to estimate uplink and beacon reception probabilities over upcoming satellite passes, a server-side planner selects among tuned access rules and a multi-pass transmission plan and communicates its decision through acknowledgments. At comparable latency, simulations show \mbox{6--9\%} less energy per delivered message than the best access rule optimized separately for each scenario, for sparse coverage with blockage or for high mobility. The controller also saves 9\% over the best common rule for heterogeneous terminals while staying within 0.7\% of the best-tuned access rule in dense constellations.
\end{abstract}


\section{Introduction}
\IEEEPARstart{D}{irect-to-satellite} Internet of Things (DtS-IoT) connects low-power terminals to low-Earth-orbit (LEO) satellites without a terrestrial gateway~\cite{centenaro2021survey,le2025survey}. In a sparse constellation, a terminal sees a satellite for a few minutes between gaps of hours, and every attempt or minute of listening drains a battery that must last for years. The energy per delivered message is therefore the figure of merit.

Four access rules address this. Blind access transmits at once and retries after a random backoff, as in LoRaWAN Class~A~\cite{lorawan104}. Beacon-triggered access listens with a low duty cycle and transmits after a satellite beacon~\cite{shenoy2024cosmac}. Pass selection transmits at passes predicted from broadcast ephemerides~\cite{3gpp36763}, and server-side schedules assign each terminal a transmission time within the predicted availability of a satellite~\cite{afhamisis2022salsa,kinman2023scheduling}. Gated listening listens for beacons only within the predicted passes. Comparisons of uplink policies for LoRa DtS-IoT fix one rule per deployment~\cite{alvarez2022uplink}, but the best rule depends on the density, blockage, motion, receiver duty cycle and load, and no single rule fits a population of different terminals.

Agentic radio-frequency intelligence~\cite{fontaine2026agentic} separates a fast loop at the terminal that senses the radio environment from a slow agentic loop that interprets events, invokes tools and pushes validated policies that expire. We adopt the dual-loop architecture of~\cite{fontaine2026agentic}, with deterministic planning at the ground network server and local policy execution at the terminal. Learned random access~\cite{alnoman2026iris} adapts decisions at each terminal on a per-slot basis but does not plan across satellite passes. To our knowledge, no prior DtS-IoT scheme uses a world model that accounts for terminal mobility and blockage to decide, at each acknowledged uplink, whether a multi-pass plan offers a lower expected cost than the best candidate access rule after accounting for signalling overhead.

In this letter, we propose agentic terminal-level access scheduling (ATLAS). Its server-side planner evaluates each candidate policy using a cost function that accounts for energy, delay, and signalling overhead, and ships the cheapest as a compact expiring policy, which the terminal executes, using beacons to check link availability. We compare it with four access families tuned per configuration at equal latency, a rule tuned once and ablations, and show where its advantage disappears, including how it shrinks as the delivery deadline tightens.

\section{System Model}
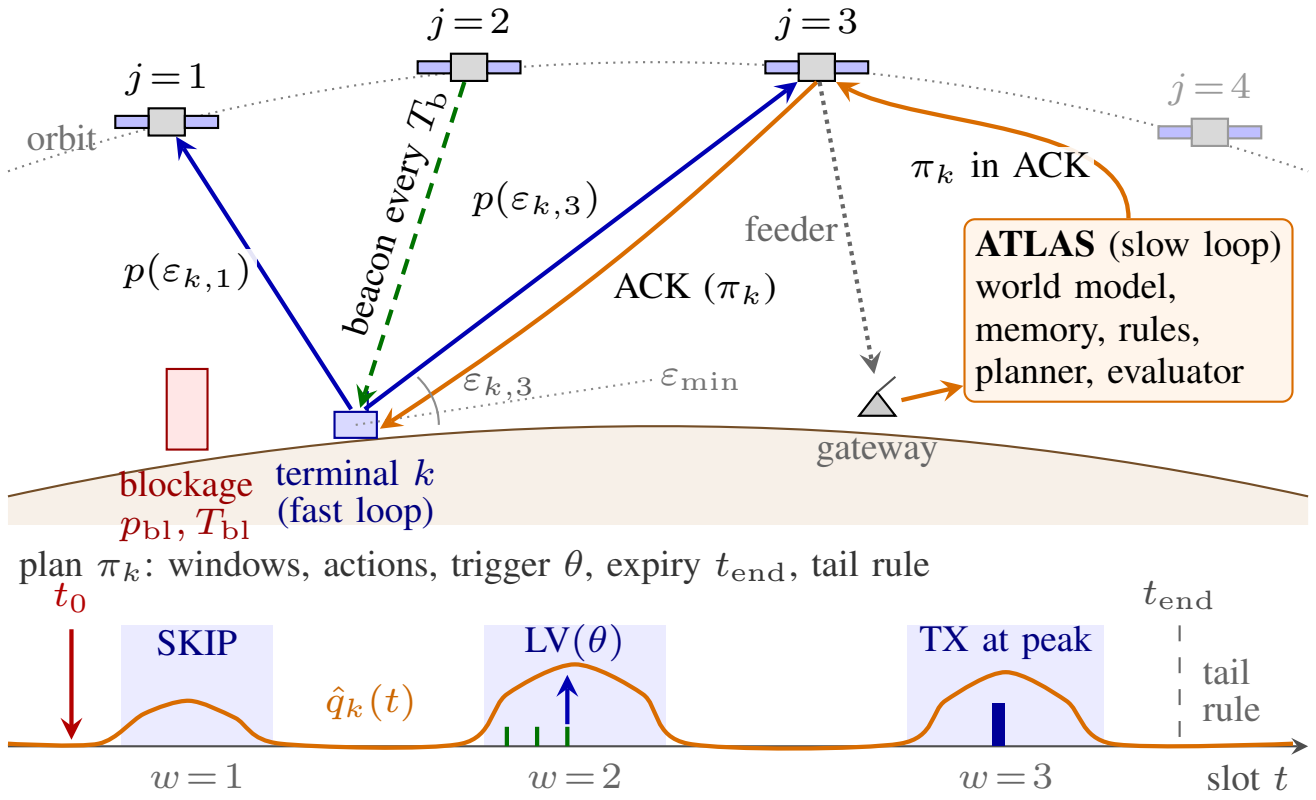
\begin{figure}[t]
\centering
\begin{tikzpicture}[x=1cm,y=0.86cm,font=\scriptsize,>=stealth,
  sat/.style={draw=black!80,fill=black!15,minimum width=0.24cm,minimum height=0.18cm,inner sep=0pt},
  pnl/.style={draw=black!70,fill=blue!25,minimum width=0.22cm,minimum height=0.08cm,inner sep=0pt},
  up/.style={->,thick,draw=blue!70!black},
  bcn/.style={->,densely dashed,thick,draw=green!45!black},
  info/.style={->,thick,draw=orange!85!black},
  lab/.style={inner sep=0.8pt,fill=white,fill opacity=0.9,text opacity=1}]
\fill[brown!12] (0,0.0) .. controls (2.8,0.72) and (5.8,0.72) .. (8.6,0.0) -- (8.6,-0.22) -- (0,-0.22) -- cycle;
\draw[brown!60!black] (0,0.0) .. controls (2.8,0.72) and (5.8,0.72) .. (8.6,0.0);
\draw[densely dotted,black!50] (0,2.5) .. controls (2.8,3.62) and (5.8,3.62) .. (8.6,2.5);
\node[black!55,anchor=south west] at (0.0,2.52) {orbit};
\foreach \n/\x/\y/\c in {1/1.05/2.88/black, 2/3.05/3.30/black, 3/5.35/3.30/black, 4/7.95/2.80/black!40}{
  \node[sat,draw=\c] (s\n) at (\x,\y) {};
  \node[pnl,draw=\c] at (\x-0.23,\y) {};
  \node[pnl,draw=\c] at (\x+0.23,\y) {};
  \node[above=1.5pt,text=\c] at (\x,\y) {$j\!=\!\n$};
}
\coordinate (k) at (2.30,0.55);
\draw[fill=blue!15,draw=blue!60!black] ($(k)+(-0.14,-0.1)$) rectangle ($(k)+(0.14,0.1)$);
\draw[blue!60!black] ($(k)+(0.08,0.1)$) -- ($(k)+(0.08,0.26)$);
\node[anchor=north,align=center,text=blue!50!black] at ($(k)+(0,-0.12)$) {terminal $k$\\[-1pt](fast loop)};
\draw[fill=red!10,draw=red!60!black] (1.05,0.36) rectangle (1.32,0.98);
\node[anchor=north,align=center,text=red!60!black] at (1.18,0.34) {blockage\\[-1pt]$p_{\mathrm{bl}},T_{\mathrm{bl}}$};
\draw[black!45,densely dotted] (k) -- ++(10:2.0);
\node[black!55,anchor=west,inner sep=1pt] at ($(k)+(10:2.0)$) {$\varepsilon_{\min}$};
\draw[up] ($(k)+(-0.03,0.12)$) -- node[lab,pos=0.5,left=1pt] {$p(\varepsilon_{k,1})$} (s1);
\draw[up] ($(k)+(0.06,0.12)$) -- node[lab,pos=0.56,above left=0pt] {$p(\varepsilon_{k,3})$} (s3);
\draw[bcn] (s2) -- node[lab,pos=0.42,sloped,above=0.5pt] {beacon every $T_{\mathrm{b}}$} ($(k)+(0.03,0.13)$);
\draw[info] (s3.south) to[bend left=5] node[lab,pos=0.50,below right=0pt] {ACK ($\pi_k$)} ($(k)+(0.16,-0.03)$);
\draw[black!45] ($(k)+(0.55,0)$) arc[start angle=0,end angle=42,radius=0.55];
\node[black!65] at ($(k)+(0.95,0.29)$) {$\varepsilon_{k,3}$};
\coordinate (gw) at (5.75,0.62);
\draw[fill=black!20] ($(gw)+(-0.12,0)$) -- ($(gw)+(0.12,0)$) -- ($(gw)+(0,0.18)$) -- cycle;
\draw[black!70] ($(gw)+(0,0.18)$) -- ++(0.12,0.12);
\node[black!60,anchor=north] at ($(gw)+(0,-0.02)$) {gateway};
\draw[->,densely dotted,thick,black!60] (s3) -- node[lab,pos=0.5,left=0.5pt] {feeder} ($(gw)+(-0.02,0.32)$);
\node[draw=orange!85!black,fill=orange!8,rounded corners=2pt,align=left,anchor=south west,inner sep=2pt,
  font=\scriptsize] (agent) at (6.32,0.72)
  {\textbf{ATLAS} (slow loop)\\world model,\\memory, rules,\\planner, evaluator};
\draw[info] ($(gw)+(0.16,0.12)$) -- (agent.west|-0,0.85);
\draw[info] (agent.north) .. controls +(0,0.75) and +(0.55,-0.35) .. node[lab,pos=0.22,left=1pt] {$\pi_k$ in ACK} (s3.south east);
\begin{scope}[yshift=-0.32cm]
\node[black!80,anchor=west] at (-0.05,-0.17) {plan $\pi_k$: windows, actions, trigger $\theta$, expiry $t_{\mathrm{end}}$, tail rule};
\foreach \a/\b/\t in {0.75/1.75/SKIP, 3.15/4.35/{LV$(\theta)$}, 5.95/7.25/{TX at peak}}{
  \fill[blue!8] (\a,-1.55) rectangle (\b,-0.62);
  \node[blue!50!black] at ({(\a+\b)/2},-0.75) {\t};
}
\draw[->,black!70] (0,-1.55) -- (8.6,-1.55) node[below left=0pt] {slot $t$};
\draw[thick,orange!85!black,smooth] plot coordinates {(0,-1.53) (0.6,-1.53) (0.9,-1.3) (1.2,-1.2) (1.5,-1.33) (1.8,-1.53)
  (3.0,-1.53) (3.3,-1.15) (3.75,-0.92) (4.2,-1.15) (4.5,-1.53) (5.9,-1.53) (6.2,-1.2) (6.6,-0.98) (7.0,-1.2) (7.3,-1.53) (8.5,-1.53)};
\node[orange!80!black,anchor=south] at (2.4,-1.5) {$\hat{q}_k(t)$};
\node[black!60] at (1.25,-1.78) {$w\!=\!1$};
\node[black!60] at (3.75,-1.78) {$w\!=\!2$};
\node[black!60] at (6.6,-1.78) {$w\!=\!3$};
\foreach \x in {3.3,3.5,3.7}{\draw[green!45!black,thick] (\x,-1.55) -- (\x,-1.4);}
\draw[->,thick,blue!70!black] (3.7,-1.38) -- (3.7,-1.0);
\fill[blue!60!black] (6.51,-1.55) rectangle (6.59,-1.22);
\draw[->,red!70!black,thick] (0.42,-0.65) -- (0.42,-1.5);
\node[red!70!black,anchor=south] at (0.42,-0.66) {$t_0$};
\draw[black!60,dashed] (7.75,-0.62) -- (7.75,-1.55);
\node[black!70,anchor=south] at (7.75,-0.64) {$t_{\mathrm{end}}$};
\node[black!60,anchor=west,align=left] at (7.78,-1.12) {tail\\[-1pt]rule};
\end{scope}
\end{tikzpicture}
\caption{System model. Top: terminal $k$, satellites, uplinks (blue), a beacon (green dashed) and the agent, which returns $\pi_k$ in the ACK (orange) through the gateway and satellite~3 to the terminal. Bottom: a plan (Section~III) with forecast $\hat{q}_k(t)$, windows $w$, actions, arrival $t_0$, expiry $t_{\mathrm{end}}$ and tail rule.}
\label{fig:system}
\end{figure}

Terminal $k$ last reached the network at slot $t=0$ from the position $\hat{\ve{x}}_k$ estimated by the network, as it has no positioning receiver. It then moves on a great circle in an unknown direction at a constant speed uniformly distributed on $[0,v_{\max}]$, and its next message arrives at slot $t_0$. In slot $t$ the satellites above the elevation mask $\varepsilon_{\min}$ form the visible set $\mathcal{J}_k(t)$, and satellite $j$ appears at elevation $\varepsilon_{k,j}(t)$. In each slot, the terminal sleeps, transmits or listens, following a policy $\pi_k$ that an agent at the server computed at the last contact and appended to the acknowledgment (ACK, Fig.~\ref{fig:system}). A satellite that decodes the uplink forwards it via a gateway in view or inter-satellite links, fast enough for the server to answer in the ACK, which the satellite then delivers to the terminal without error. In sparse constellations such a path is rare, and a copy of the agent must then run on board.

A Walker Star constellation of $N$ satellites in $P$ planes orbits at altitude $h$ with inclination $i$, where $P$ is the divisor of $N$ closest to $\sqrt{N}$, the phasing factor is 1, and the epoch is random~\cite{jalali2026feeding}. 
Terminals transmit with power $P_{\mathrm{tx}}$ using LoRa with spreading factor (SF) 12 in a 125-kHz channel near 915~MHz, which the AU915 plan allows when its 400-ms dwell limit is off~\cite{rp002}. Satellites have sensitivity $P_{\mathrm{sens}}$~\cite{sx1276} and track the Doppler rate, which SF12 does not tolerate near zenith otherwise~\cite{ullah2024doppler}. The mean link margin $\gamma(\varepsilon)$ follows the free-space loss over the slant range at elevation $\varepsilon$, and log-normal shadowing with standard deviation $\sigma$ gives the per-satellite success $p(\varepsilon)=Q(-\gamma(\varepsilon)/\sigma)$, with $Q$ the Gaussian tail function. Terrain and vegetation block the terminal as a two-state Markov chain~\cite{lutz1991land} with blocked fraction $p_{\mathrm{bl}}$ and mean blocked time $T_{\mathrm{bl}}$, and $\chi_k(t)=1$ marks the clear state, outside which no satellite is reachable. An uplink in slot $t$ then succeeds with the following macro-diversity probability:
\begin{equation}
q_k(t) = \chi_k(t)\Big[1-\prod_{j\in\mathcal{J}_k(t)}\big(1-p(\varepsilon_{k,j}(t))\big)\Big].
\label{eq:q}
\end{equation}

Each satellite broadcasts every $T_{\mathrm{b}}$ seconds a 0.3-s beacon in the Class-B format of~\cite{lorawan104} (SF12 at 500~kHz), used as an uplink trigger as in~\cite{shenoy2024cosmac}, with a margin 3~dB above the uplink and success $\beta(\varepsilon)=Q(-(\gamma(\varepsilon)+3)/\sigma)$. The beacon carries the satellite position, from which the terminal computes $\varepsilon$ at $\hat{\ve{x}}_k$, and a trigger $\theta$ accepts it only if $p(\varepsilon)\ge\theta$. A terminal that keeps time on the beacons listens for $DT_{\mathrm{b}}$ seconds at each beacon instant, with a duty cycle $D$. With independent beacons from the visible satellites $\mathcal{J}_k^{\theta}(t)$ that pass the trigger, it accepts one in a slot of $\Delta$ seconds with the following probability:
\begin{equation}
b_k^{\theta}(t) = \chi_k(t)\Big[1-\prod_{j\in\mathcal{J}_k^{\theta}(t)}\big(1-\beta(\varepsilon_{k,j}(t))\big)^{\Delta/T_{\mathrm{b}}}\Big].
\label{eq:b}
\end{equation}

Slots last $\Delta=15$~s, longer than a 10-byte frame of duration $\tau$. Satellites decode independently, and the server keeps the first copy. Sections~\ref{sec:res_n}--\ref{sec:res_adapt} treat one terminal at a time, and Section~\ref{sec:res_load} adds co-channel interference, with packets at random offsets within their slots and capture at 6~dB~\cite{bor2016lora}.

Energies are normalized to the battery energy $E_{\mathrm{tx}}$ of one transmitted frame, and $\kappa$ is the ratio of the receive and transmit supply currents. An attempt with its ACK window $T_{\mathrm{ack}}$ costs $c_{\mathrm{tx}}=1+\kappa T_{\mathrm{ack}}/\tau$, a listening slot $c_{\mathrm{L}}=\kappa D\Delta/\tau$, and 48 bytes appended to an ACK, which take $T_\pi$ seconds at 125~kHz, $c_\pi=\kappa T_\pi/\tau$. Message $m$ arrives at $t_{0,m}$ and is delivered if it reaches the server before $t_{0,m}+T_{\mathrm{d}}$. Besides the packet delivery ratio (PDR) and the mean latency of the delivered messages, we report, with $E_m$ the energy spent on message $m$, the energy per delivered message defined as follows:
\begin{equation}
\eta = \frac{\sum_m E_m}{\sum_m \mathbf{1}\{m \text{ delivered}\}}.
\label{eq:eta}
\end{equation}

\section{Agentic Dual-Loop Uplink Control}

\begin{algorithm}[t]
\caption{ATLAS at a contact of terminal $k$}
\label{alg:atlas}
\begin{algorithmic}[1]
\small
\REQUIRE $\hat{\ve{x}}_k$, $v_{\max}$, $(p_{\mathrm{bl}},T_{\mathrm{bl}})$ from memory, ephemeris, $\mu$, $\lambda$, rules $\mathcal{R}$
\STATE Place $S$ trajectories $\ve{x}_k^{(s)}$ from $\hat{\ve{x}}_k$, at rest and on two speed rings
\STATE Forecast $q_k^{(s)}(t)$ and $b_k^{\theta,(s)}(t)$ by~\eqref{eq:q} and~\eqref{eq:b} with $\chi_k(t)=1$
\STATE Cut the windows $w=1,\dots,W$ where $\hat{q}_k(t)\ge0.02$
\STATE \textbf{if} $\lambda>0$: keep only the B, T and G rules in $\mathcal{R}$
\STATE \textbf{for} $r\in\mathcal{R}$: evaluate $E_r$, $d_r$, $n_r$ on the blockage chains, with $\psi_r(w)$ from~\eqref{eq:psi}
\STATE $r^\star\leftarrow\arg\min_r C_r$, with $C_r$ from~\eqref{eq:cost}
\STATE \textbf{if} $\lambda=0$: solve~\eqref{eq:dp} backward from $V_{W+1}=C_{r^\star}$
\STATE \textbf{if} $\lambda=0$: compile $\pi_k$ (first $W_{\max}$ active windows, $t_{\mathrm{end}}$, tail rule) at cost $C_\pi$
\STATE \textbf{if} $\lambda=0$ and $C_\pi<C_{r^\star}$ as in~\eqref{eq:int}: append $\pi_k$ to the ACK
\STATE \textbf{else} append the one-byte index of $r^\star$ to the ACK
\end{algorithmic}
\end{algorithm}
In~\eqref{eq:q} and~\eqref{eq:b} the elevations follow from the orbits and the terminal position, whereas blockage and shadowing change within minutes or per attempt, and only the terminal observes them. As in~\cite{fontaine2026agentic}, a slow loop at the server exploits the predictable part and a fast loop on the terminal senses the local part. The slow loop is a deterministic planner with tools, in control terms, receding-horizon stochastic planning with an acceptance test. The agentic framing adds policies that expire into a fallback rule and an interface for a language model. Algorithm~\ref{alg:atlas} lists one contact of this loop.

At each contact the agent recalls $\hat{\ve{x}}_k$, $v_{\max}$ and $(p_{\mathrm{bl}},T_{\mathrm{bl}})$ from its memory, which the simulations fill with the true values and which in practice the terminal class and the reported failures would supply. The forecast shares the simulation model, and Section~\ref{sec:res_adapt} tests memory errors only. The agent places $S$ hypothesized trajectories $\ve{x}_k^{(s)}$ from $\hat{\ve{x}}_k$, the first at rest and $(S-1)/2$ on a ring at each of $v_{\max}/4$ and $3v_{\max}/4$, and a forecast tool evaluates~\eqref{eq:q} and~\eqref{eq:b} on each with $\chi_k(t)=1$, which yields $q_k^{(s)}(t)$ and $b_k^{\theta,(s)}(t)$. The contact windows ${w=1,\dots,W}$ are runs of slots, cut every 20~min, in which the forecast at rest $\hat{q}_k(t)=q_k^{(1)}(t)$ reaches 0.02, and the terminal predicts them from the ephemeris and $\hat{\ve{x}}_k$.

The rule library comprises four families. Blind access (B) retries after a uniformly distributed backoff of up to $2T_{\mathrm{bo}}$. Beacon-triggered access (T) listens with duty cycle $D$ and transmits on every beacon that meets the trigger $\theta$ until success. Pass selection (P) transmits at the peak of $\hat{q}_k(t)$ in each window with a peak of at least $q_{\min}$ until success.
Gated listening (G) applies T only within these windows, starting at the window onset or when $\hat{q}_k(t)$ reaches half its peak. If no window remains before the deadline, P falls back to B with a 10-min backoff and G to T with the same trigger.
P and G require daily ephemeris downloads, costing $0.14c_\pi$ per message in steady use. Both rules, plans, and T with $\theta>0$ require $\hat{\ve{x}}_k$, which occupies four bytes of the ACK. For each rule $r$, the evaluation tool computes the expected energy $E_r$, delay $d_r$ in hours, and signaling overhead $n_r$ in units of $c_\pi$ until delivery, along with the corresponding cost:
\begin{equation}
C_r=E_r+\mu d_r+n_r c_\pi,
\label{eq:cost}
\end{equation}
where $\mu$ prices an hour of delay in $E_{\mathrm{tx}}$. The tool prices the rule as the fast loop runs it, on the blockage chain of each hypothesis, and averages over the hypotheses and the next arrival time. Monte Carlo runs of the fast loop on the hypotheses confirm its costs with a median error below 1\%.

A plan prescribes one action per window. SKIP sleeps through the window, and TX transmits once at its peak. LV$(\theta)$ listens from the window start or the half peak and transmits on every beacon that passes $\theta$ until success or the window end. The evaluate tool returns the expected energy $c_w^a$, success probability $s_w^a$ and delay $d_w^a$ of action $a$ in window $w$. With $g_w$ the hours between the starts of windows $w$ and ${w+1}$, a planning tool solves by backward induction the following recursion:
\begin{equation}
V_w=\min_{a}\big\{c_w^a+s_w^a\mu d_w^a+(1-s_w^a)(\mu g_w+V_{w+1})\big\},
\label{eq:dp}
\end{equation}
where $c_w^a=s_w^a=d_w^a=0$ for SKIP and $V_{W+1}$ is the cost of the cheapest rule at the end of the 24-h horizon.

A compile tool keeps the first $W_{\max}$ active windows and sets the expiry $t_{\mathrm{end}}$ at the end of the last one. A message that arrives before $t_{\mathrm{end}}$ runs these windows and then a tail rule, chosen to minimize the cost averaged over the arrival time, and a later message runs the tail rule at once. The plan codes each window up to $t_{\mathrm{end}}$ in one bit for SKIP and four bits otherwise, and the tail rule in one byte. Its cost $C_\pi$ adds this download, at $c_\pi$ per 48 bytes, $\hat{\ve{x}}_k$ and the ephemeris, and the agent ships the plan only if the following test holds:
\begin{equation}
C_\pi < \min_r C_r,
\label{eq:int}
\end{equation}
and otherwise it appends to the ACK the one-byte index of the cheapest rule. The fast loop on the terminal runs the shipped rule or follows the plan, which it leaves for the tail rule after $t_{\mathrm{end}}$ or when no kept window starts before the deadline. The forecast costs $\mathcal{O}(SNH)$ and each evaluation costs $\mathcal{O}(SH)$ for $H$ slots, at 28 and 124~ms per contact on one core at $N=96$.

Under load, knowing the regional message rate $\lambda$ per slot, the agent assumes that every terminal of the region runs the same rule $r$. Window $w$ then carries the messages that arrive after the start of the previous window in which the trigger of $r$ fires. They spread over the slots of $w$ in which the trigger is expected to fire, widened by a random transmit delay after the beacon. With $\rho_r(w)$ the ratio of the arrival slots to these slots and $\nu=2\tau/(\Delta-\tau)$, an attempt survives the other packets with the following probability:
\begin{equation}
\psi_r(w)=\exp\bigl(-\nu\lambda\rho_r(w)\bigr),
\label{eq:psi}
\end{equation}
which multiplies the forecast success of $r$ in $w$. Blind attempts spread uniformly in time, giving $\psi=\exp(-\nu\lambda/\bar{s})$, where $\bar{s}$ is the mean success of an attempt. Under load, the agent ships only B, T and G rules, since plans and pass selection put the terminals of a region on the same peaks.

\section{Results}\label{sec:res}
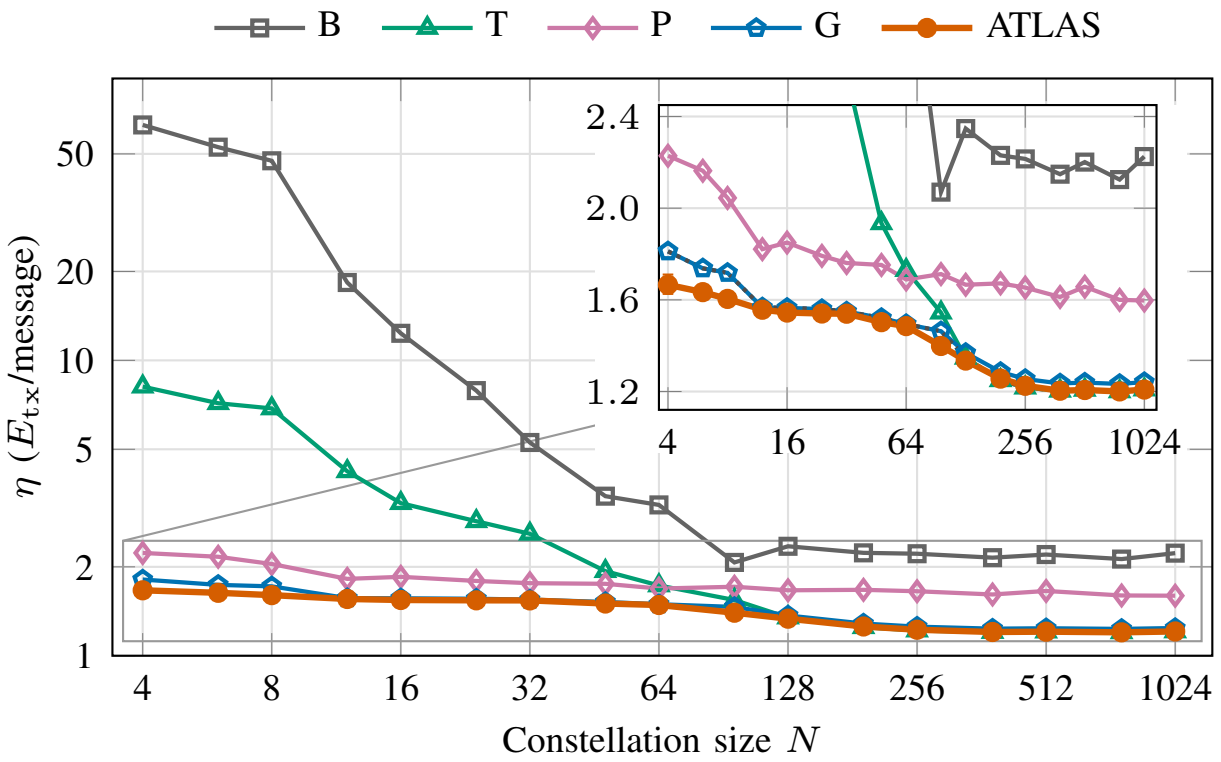
\begin{figure}[t]
\centering
\begin{tikzpicture}
\begin{axis}[name=main, width=\columnwidth, height=5.4cm, scale only axis=false,
  xmode=log, log basis x=2, xmin=3.4, xmax=1250,
  xtick={4,8,16,32,64,128,256,512,1024}, xticklabels={4,8,16,32,64,128,256,512,1024},
  ymode=log, ymin=1, ymax=90, ytick={1,2,5,10,20,50}, yticklabels={1,2,5,10,20,50},
  xlabel={Constellation size $N$}, ylabel={$\eta$ ($E_{\mathrm{tx}}$/message)},
  ylabel style={yshift=-4pt}, xlabel style={yshift=2pt}, grid=major,
  legend columns=5, legend cell align=left,
  legend style={at={(0.5,1.02)}, anchor=south, draw=none, fill=none,
    /tikz/every even column/.append style={column sep=5pt}}]
\coordinate (zbl) at (axis cs:3.6,1.12);
\coordinate (ztr) at (axis cs:1180,2.45);
\coordinate (ibl) at (axis cs:64,6.8);
\draw[black!40, thin] (zbl|-ztr) -- (ibl);
\addplot[mBlind] table[x=N, y=blind_at] {data/fig2_vsN.dat};
\addlegendentry{B}
\addplot[mDetect] table[x=N, y=detect_at] {data/fig2_vsN.dat};
\addlegendentry{T}
\addplot[mPass] table[x=N, y=pass_t_at] {data/fig2_vsN.dat};
\addlegendentry{P}
\addplot[mGated] table[x=N, y=gated_at] {data/fig2_vsN.dat};
\addlegendentry{G}
\addplot[mAgent, ebar] table[x=N, y=agent_E, y error plus expr=\thisrow{agent_Ehi}-\thisrow{agent_E},
  y error minus expr=\thisrow{agent_E}-\thisrow{agent_Elo}] {data/fig2_vsN.dat};
\addlegendentry{ATLAS}
\addplot[lowpdr, forget plot] table[x=N, y expr={\thisrow{blind_pdr}<0.99 ? \thisrow{blind_at} : 0.1}] {data/fig2_vsN.dat};
\addplot[lowpdr, forget plot] table[x=N, y expr={\thisrow{detect_pdr}<0.99 ? \thisrow{detect_at} : nan}] {data/fig2_vsN.dat};
\addplot[lowpdr, forget plot] table[x=N, y expr={\thisrow{pass_t_pdr}<0.99 ? \thisrow{pass_t_at} : nan}] {data/fig2_vsN.dat};
\addplot[lowpdr, forget plot] table[x=N, y expr={\thisrow{gated_pdr}<0.99 ? \thisrow{gated_at} : nan}] {data/fig2_vsN.dat};
\draw[black!40, thin] (zbl) rectangle (ztr);
\end{axis}
\coordinate (itr) at ($(main.north east)+(-10.5pt,-5pt)$);
\path let \p1=($(itr)-(ibl)$) in \pgfextra{\xdef\insetwidth{\x1}\xdef\insetheight{\y1}};
\fill[white] ($(ibl)+(-12pt,-8pt)$) rectangle ($(itr)+(5.7pt,0pt)$);
\begin{axis}[name=inset, at={(ibl)}, anchor=south west, scale only axis, width=\insetwidth, height=\insetheight,
  xmode=log, log basis x=2, xmin=3.6, xmax=1180,
  xtick={4,16,64,256,1024}, xticklabels={4,16,64,256,1024},
  ymin=1.12, ymax=2.45, ytick={1.2,1.6,2.0,2.4},
  yticklabel style={/pgf/number format/.cd, fixed, fixed zerofill, precision=1},
  tick label style={font=\scriptsize}, grid=major, axis background/.style={fill=white}]
\addplot[mBlind] table[x=N, y=blind_at] {data/fig2_vsN.dat};
\addplot[mDetect] table[x=N, y=detect_at] {data/fig2_vsN.dat};
\addplot[mPass] table[x=N, y=pass_t_at] {data/fig2_vsN.dat};
\addplot[mGated] table[x=N, y=gated_at] {data/fig2_vsN.dat};
\addplot[mHull] table[x=N, y=best_at] {data/fig2_vsN.dat};
\addplot[mAgent, ebar] table[x=N, y=agent_E, y error plus expr=\thisrow{agent_Ehi}-\thisrow{agent_E},
  y error minus expr=\thisrow{agent_E}-\thisrow{agent_Elo}] {data/fig2_vsN.dat};
\end{axis}
\end{tikzpicture}
\caption{Energy per delivered message versus constellation size, each family (B blind, T beacon-triggered, P pass selection, G gated listening) tuned per size and read at the agent's latency, with 95\% intervals at most $\pm2.7\%$. Inset: zoom, best benchmark dotted.}
\label{fig:vsN}
\end{figure}

\begin{figure}[t]
\centering
\begin{tikzpicture}
\begin{axis}[
  width=\columnwidth+45pt-2.85em, height=5.4cm, tick align=outside, xtick pos=bottom, ytick pos=left,
  xmin=2.085, xmax=10.085, ymin=-0.05, ymax=0.55,
  xtick={2.585,3.585,4.585,5.585,6.585,7.585,8.585,9.585}, xticklabels={6,12,24,48,96,192,384,768},
  ytick={0,0.1,0.2,0.3,0.4,0.5},
  xlabel={Constellation size $N$}, ylabel={Blocked fraction $p_{\mathrm{bl}}$},
  xlabel style={yshift=2pt}, ylabel style={yshift=0.33pt, inner ysep=0pt},
  colormap={ratio}{rgb255(0cm)=(67,147,195); rgb255(6cm)=(146,197,222); rgb255(10cm)=(247,247,247);
    rgb255(12cm)=(214,96,77)},
  point meta min=0.90, point meta max=1.02,
  enlargelimits=false, axis on top]
\addplot[matrix plot*, shader=faceted, faceted color=white, line width=0.6pt, mesh/cols=8, point meta=explicit,
  visualization depends on={value \thisrow{best} \as \bestcode},
  visualization depends on={value \thisrow{lo} \as \ratiolo},
  visualization depends on={value \thisrow{hi} \as \ratiohi},
  nodes near coords={\ifcase\bestcode B\or T\or P\or G\fi\hspace{2pt}%
    \begingroup\pgfmathtruncatemacro\ratiosig{or(\ratiohi<1,\ratiolo>1)}\ifnum\ratiosig=1 \boldmath\fi
    \pgfmathprintnumber[fixed,precision=2,zerofill]{\pgfplotspointmeta}\endgroup},
  every node near coord/.append style={font=\scriptsize, anchor=center, inner sep=0pt, text=black}]
  table[x=log2N, y=pB, meta=ratio] {data/fig3_heat_matrix.dat};
\end{axis}
\end{tikzpicture}%
\caption{Ratio of the agent's energy to that of the best benchmark at the agent's latency, with the letter of the best family as in Fig.~\ref{fig:vsN}. Bold: 95\% interval excludes 1.}
\label{fig:heat}
\end{figure}
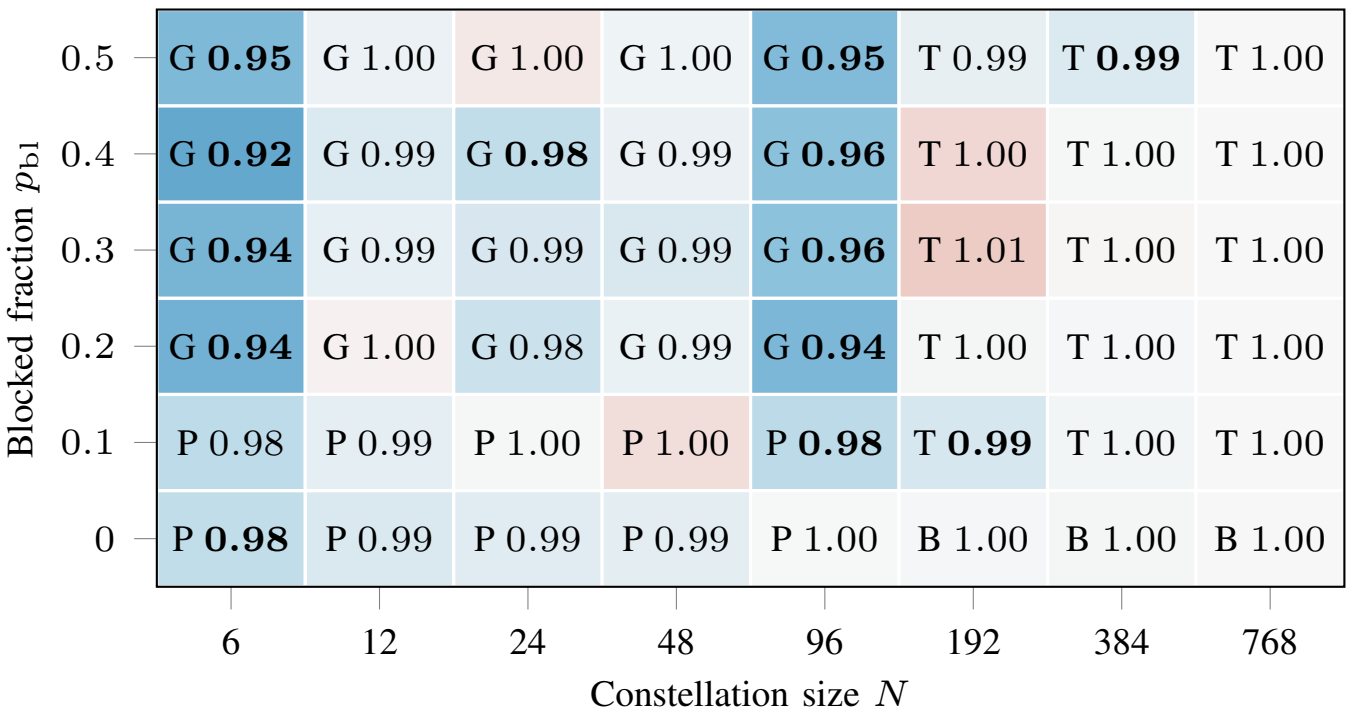

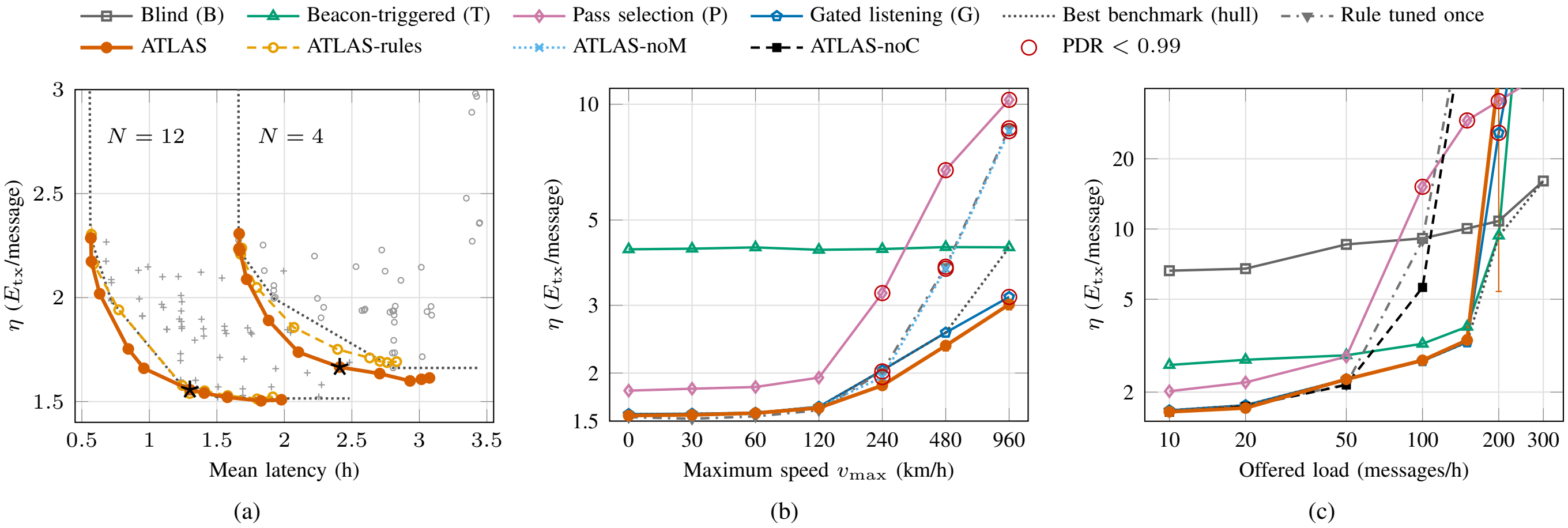
\begin{figure*}[t]
\centering
\begin{tikzpicture}
\begin{axis}[hide axis, scale only axis, width=1mm, height=1mm, xmin=0, xmax=1, ymin=0, ymax=1,
  legend columns=6, legend cell align=left, legend style={draw=none, fill=none, font=\scriptsize,
    /tikz/every even column/.append style={column sep=5pt}}]
\addlegendimage{mBlind}\addlegendentry{Blind (B)}
\addlegendimage{mDetect}\addlegendentry{Beacon-triggered (T)}
\addlegendimage{mPass}\addlegendentry{Pass selection (P)}
\addlegendimage{mGated}\addlegendentry{Gated listening (G)}
\addlegendimage{mHull}\addlegendentry{Best benchmark (hull)}
\addlegendimage{mFixed}\addlegendentry{Rule tuned once}
\addlegendimage{mAgent}\addlegendentry{ATLAS}
\addlegendimage{mRules}\addlegendentry{ATLAS-rules}
\addlegendimage{mNoM}\addlegendentry{ATLAS-noM}
\addlegendimage{mNoC}\addlegendentry{ATLAS-noC}
\addlegendimage{lowpdr}\addlegendentry{PDR${}<0.99$}
\end{axis}
\end{tikzpicture}\\[1pt]
\begin{minipage}[b]{0.32\textwidth}\centering
\begin{tikzpicture}
\begin{axis}[width=1.1\linewidth, height=5.4cm, scale only axis=false,
  xmin=0.45, xmax=3.55, ymin=1.4, ymax=3.0, xtick={0.5,1,...,3.5}, ytick={1.5,2,2.5,3},
  xlabel={Mean latency (h)}, ylabel={$\eta$ ($E_{\mathrm{tx}}$/message)},
  xlabel style={yshift=2pt}, ylabel style={yshift=-4pt}, grid=major, clip mode=individual]
\addplot[only marks, mark=o, mark size=0.9pt, black!40, restrict expr to domain={\thisrow{ok}}{0.5:1.5}]
  table[x=lat, y=E] {data/mu_bench_N4.dat};
\addplot[only marks, mark=+, mark size=1.1pt, black!40, restrict expr to domain={\thisrow{ok}}{0.5:1.5}]
  table[x=lat, y=E] {data/mu_bench_N12.dat};
\addplot[mHull] table[x=lat, y=E] {data/mu_hull_N4.dat};
\addplot[mHull] table[x=lat, y=E] {data/mu_hull_N12.dat};
\addplot[mRules] table[x=rlat, y=rE] {data/mu_front_N4.dat};
\addplot[mRules] table[x=rlat, y=rE] {data/mu_front_N12.dat};
\addplot[mAgent] table[x=lat, y=E] {data/mu_front_N4.dat};
\addplot[mAgent] table[x=lat, y=E] {data/mu_front_N12.dat};
\addplot[only marks, mark=star, mark size=3pt, black, thick, restrict expr to domain={\thisrow{mu}}{0.15:0.25}]
  table[x=lat, y=E] {data/mu_front_N4.dat};
\addplot[only marks, mark=star, mark size=3pt, black, thick, restrict expr to domain={\thisrow{mu}}{0.15:0.25}]
  table[x=lat, y=E] {data/mu_front_N12.dat};
\addplot[lowpdr] table[x=lat, y expr={\thisrow{PDR}<0.99 ? \thisrow{E} : nan}] {data/mu_front_N4.dat};
\addplot[lowpdr] table[x=lat, y expr={\thisrow{PDR}<0.99 ? \thisrow{E} : nan}] {data/mu_front_N12.dat};
\addplot[lowpdr] table[x=rlat, y expr={\thisrow{rPDR}<0.99 ? \thisrow{rE} : nan}] {data/mu_front_N4.dat};
\addplot[lowpdr] table[x=rlat, y expr={\thisrow{rPDR}<0.99 ? \thisrow{rE} : nan}] {data/mu_front_N12.dat};
\node[font=\scriptsize, anchor=west] at (axis cs:1.72,2.78) {$N=4$};
\node[font=\scriptsize, anchor=west] at (axis cs:0.6,2.78) {$N=12$};
\end{axis}
\end{tikzpicture}\\[-3pt]
{\footnotesize (a)}
\end{minipage}\hfill
\begin{minipage}[b]{0.32\textwidth}\centering
\begin{tikzpicture}
\begin{axis}[width=1.1\linewidth, height=5.4cm, scale only axis=false,
  xmin=-0.3, xmax=6.3, xtick={0,...,6}, xticklabels={0,30,60,120,240,480,960},
  ymode=log, ymin=1.5, ymax=11, ytick={1.5,2,3,5,10}, yticklabels={1.5,2,3,5,10},
  xlabel={Maximum speed $v_{\max}$ (km/h)}, ylabel={$\eta$ ($E_{\mathrm{tx}}$/message)},
  xlabel style={yshift=2pt}, ylabel style={yshift=-4pt}, grid=major]
\addplot[mDetect] table[x expr=\coordindex, y=detect_at] {data/fig4_vsv.dat};
\addplot[mPass] table[x expr=\coordindex, y=pass_t_at] {data/fig4_vsv.dat};
\addplot[mGated] table[x expr=\coordindex, y=gated_at] {data/fig4_vsv.dat};
\addplot[mHull] table[x expr=\coordindex, y=best_at] {data/fig4_vsv.dat};
\addplot[mFixed] table[x expr=\coordindex, y=fixed_E] {data/fig4_vsv.dat};
\addplot[mNoM] table[x expr=\coordindex, y=agent_noM_E] {data/fig4_vsv.dat};
\addplot[mAgent, ebar] table[x expr=\coordindex, y=agent_E, y error plus expr=\thisrow{agent_Ehi}-\thisrow{agent_E},
  y error minus expr=\thisrow{agent_E}-\thisrow{agent_Elo}] {data/fig4_vsv.dat};
\addplot[lowpdr] table[x expr=\coordindex, y expr={\thisrow{pass_t_pdr}<0.99 ? \thisrow{pass_t_at} : nan}] {data/fig4_vsv.dat};
\addplot[lowpdr] table[x expr=\coordindex, y expr={\thisrow{gated_pdr}<0.99 ? \thisrow{gated_at} : nan}] {data/fig4_vsv.dat};
\addplot[lowpdr] table[x expr=\coordindex, y expr={\thisrow{fixed_PDR}<0.99 ? \thisrow{fixed_E} : nan}] {data/fig4_vsv.dat};
\addplot[lowpdr] table[x expr=\coordindex, y expr={\thisrow{agent_noM_PDR}<0.99 ? \thisrow{agent_noM_E} : nan}] {data/fig4_vsv.dat};
\end{axis}
\end{tikzpicture}\\[-3pt]
{\footnotesize (b)}
\end{minipage}\hfill
\begin{minipage}[b]{0.32\textwidth}\centering
\begin{tikzpicture}
\begin{axis}[width=1.1\linewidth, height=5.4cm, scale only axis=false,
  xmode=log, xmin=8, xmax=360, xtick={10,20,50,100,200,300}, xticklabels={10,20,50,100,200,300},
  ymode=log, ymin=1.5, ymax=40, ytick={2,5,10,20}, yticklabels={2,5,10,20},
  xlabel={Offered load (messages/h)}, ylabel={$\eta$ ($E_{\mathrm{tx}}$/message)},
  xlabel style={yshift=2pt}, ylabel style={yshift=-4pt}, grid=major, unbounded coords=jump]
\addplot[mBlind] table[x=rate, y=blind_at] {data/load.dat};
\addplot[mDetect] table[x=rate, y=detect_at] {data/load.dat};
\addplot[mPass] table[x=rate, y=pass_t_at] {data/load.dat};
\addplot[mGated] table[x=rate, y=gated_at] {data/load.dat};
\addplot[mHull] table[x=rate, y expr=\thisrow{agent_E}/\thisrow{best_ratio}] {data/load.dat};
\addplot[mFixed] table[x=rate, y=fixed_E] {data/load.dat};
\addplot[mNoC] table[x=rate, y=nocoord_E] {data/load.dat};
\addplot[mAgent, ebar] table[x=rate, y=agent_E, y error plus expr=\thisrow{agent_Ehi}-\thisrow{agent_E},
  y error minus expr=\thisrow{agent_E}-\thisrow{agent_Elo}] {data/load.dat};
\addplot[lowpdr] table[x=rate, y expr={\thisrow{pass_t_pdr}<0.99 ? \thisrow{pass_t_at} : nan}] {data/load.dat};
\addplot[lowpdr] table[x=rate, y expr={\thisrow{gated_pdr}<0.99 ? \thisrow{gated_at} : nan}] {data/load.dat};
\addplot[lowpdr] table[x=rate, y expr={\thisrow{detect_pdr}<0.99 ? \thisrow{detect_at} : nan}] {data/load.dat};
\addplot[lowpdr] table[x=rate, y expr={\thisrow{fixed_PDR}<0.99 ? \thisrow{fixed_E} : nan}] {data/load.dat};
\addplot[lowpdr] table[x=rate, y expr={\thisrow{nocoord_PDR}<0.99 ? \thisrow{nocoord_E} : nan}] {data/load.dat};
\addplot[lowpdr] table[x=rate, y expr={\thisrow{agent_PDR}<0.99 ? \thisrow{agent_E} : nan}] {data/load.dat};
\end{axis}
\end{tikzpicture}\\[-3pt]
{\footnotesize (c)}
\end{minipage}
\caption{(a) Energy-latency fronts of ATLAS and ATLAS-rules for $\mu$ from 0.01 to 20~$E_{\mathrm{tx}}$/h (star: $\mu=0.2$), with the benchmark settings of PDR${}\ge0.99$ (gray circles: $N=4$, plus signs: $N=12$) and their lower convex hull (dotted). (b) Energy versus maximum speed at $N=12$ on a nonuniform axis, with blind access at 17--20~$E_{\mathrm{tx}}$ off the axis. (c) Energy versus offered load at $N=24$ in a region of 500-km radius, with the rule tuned once at 10~messages/h and methods off the axis collapsed. In (b) and (c) the families are read at the agent's latency, and bars show their 95\% intervals.}
\vspace{-2mm}
\label{fig:maps}
\end{figure*}

By default, $h=600$~km, $i=87^\circ$, $\varepsilon_{\min}=10^\circ$, antenna gains of 0 and 3~dBi at the terminal and satellite with 3~dB of extra losses, $P_{\mathrm{tx}}=20$~dBm, $P_{\mathrm{sens}}=-136$~dBm, $\sigma=4$~dB, $T_{\mathrm{b}}=30$~s, $D=0.01$, $\kappa=0.1$~\cite{sx1276}, $\tau=T_{\mathrm{ack}}=1$~s, $T_\pi=1.5$~s, $p_{\mathrm{bl}}=0.3$, $T_{\mathrm{bl}}=300$~s and $v_{\max}=30$~km/h. The arrival time $t_0$ is exponential with mean 4~h, truncated at 12~h, and $T_{\mathrm{d}}=12$~h. The agent uses $S=17$, $W_{\max}=12$ and $\mu=0.2~E_{\mathrm{tx}}$/h. Each point averages 1000 terminals placed uniformly on Earth, each with three draws of its next message.

The benchmarks are the four families, each tuned per configuration by exhaustive search over $T_{\mathrm{bo}}\in\{2,10,30\}$~min, $\theta\in\{0,0.5,0.8\}$, the two starts of G and nine thresholds $q_{\min}$ from 0 to 0.97 (four under load). A setting is reliable if it delivers at least 99\% of the messages. We read each family at the agent's mean latency on the lower convex hull of its reliable settings, which time-sharing achieves, or at its fastest reliable setting if it cannot reach that latency, and ring a family without a reliable setting at its most reliable one. The best benchmark is the lower of two energies at the agent's mean latency: that of the most energy-efficient reliable family and that of the lower convex hull of the reliable settings pooled over all four families. Intervals are paired 95\% bootstraps over terminals or runs.

The rule, tuned once, minimizes $\eta$ plus $\mu$ times the mean latency at $N=12$, yielding gated listening from the half peak with $\theta=0.8$ and $q_{\min}=0.9$. The ablations ship rules only (ATLAS-rules), drop the motion model with $S=1$ (ATLAS-noM) or ignore the load (ATLAS-noC). Under load, the static terminals of a region share one channel and follow the policy planned at their previous message, with a random transmit delay of up to 60~s after a beacon.

Each window, strong or weak by its peak, poses one trade: spend energy on it or wait for a later one at the price $\mu$ per hour. A rule settles it alike in every window, whereas the plan~\eqref{eq:dp} weighs each window against those that follow.

\subsection{Constellation Size and Blockage}\label{sec:res_n}
\emph{Planning pays in sparse constellations.} In Fig.~\ref{fig:vsN} blind and beacon-triggered access fall steeply with $N$, since they pay while no satellite is in view. With the default blockage and up to eight satellites, the agent needs 6--8\% less energy than gated listening, the best benchmark. Strong windows come there in bursts that are often hours apart. Like gated listening, the plan sleeps through weak windows and listens for a beacon before it transmits in strong ones, but it uses a mediocre window mainly when no strong one follows for hours. Gated listening judges each window by its own peak, regardless of what follows.

From 12 to 64 satellites, a strong window follows almost every mediocre one within a few hours, a threshold chooses nearly as well, and the agent matches the best benchmark by shipping the cheapest rule. The agent gains again at $N=96$, where a terminal near the equator almost always sees a satellite but a high one only part of the time. There the plan listens only in windows where a beacon soon passes the trigger, and the attempt rarely fails, whereas gated listening, which sees only the peak, listens in many more windows. From 128 satellites, a satellite is always in view, and the agent needs at most 0.7\% more energy than beacon-triggered access, the best benchmark.

In Fig.~\ref{fig:heat} the best family changes, as blockage grows, from one that transmits without listening to one that listens first, since a beacon shows a clear line of sight before an attempt is spent. The agent gains at $N=6$ and 96 once listening pays and barely leads without blockage, where it transmits at peaks.

\subsection{Energy-Latency Trade-Off}\label{sec:res_mu}
Along the fronts of Fig.~\ref{fig:maps}(a), cheap delay lets a terminal wait for strong windows, and costly delay makes it use every window at its first beacon. In between, a mediocre window pays off when the next strong one is far, which a plan checks per window and a threshold cannot. There the agent lies well below the hull, and ATLAS-rules near it. At $N=12$ the default price, marked by a star, lies where a threshold suffices. At the left ends, where costly delay leaves no window to skip, the agent meets the hull and no longer beats the best benchmark.

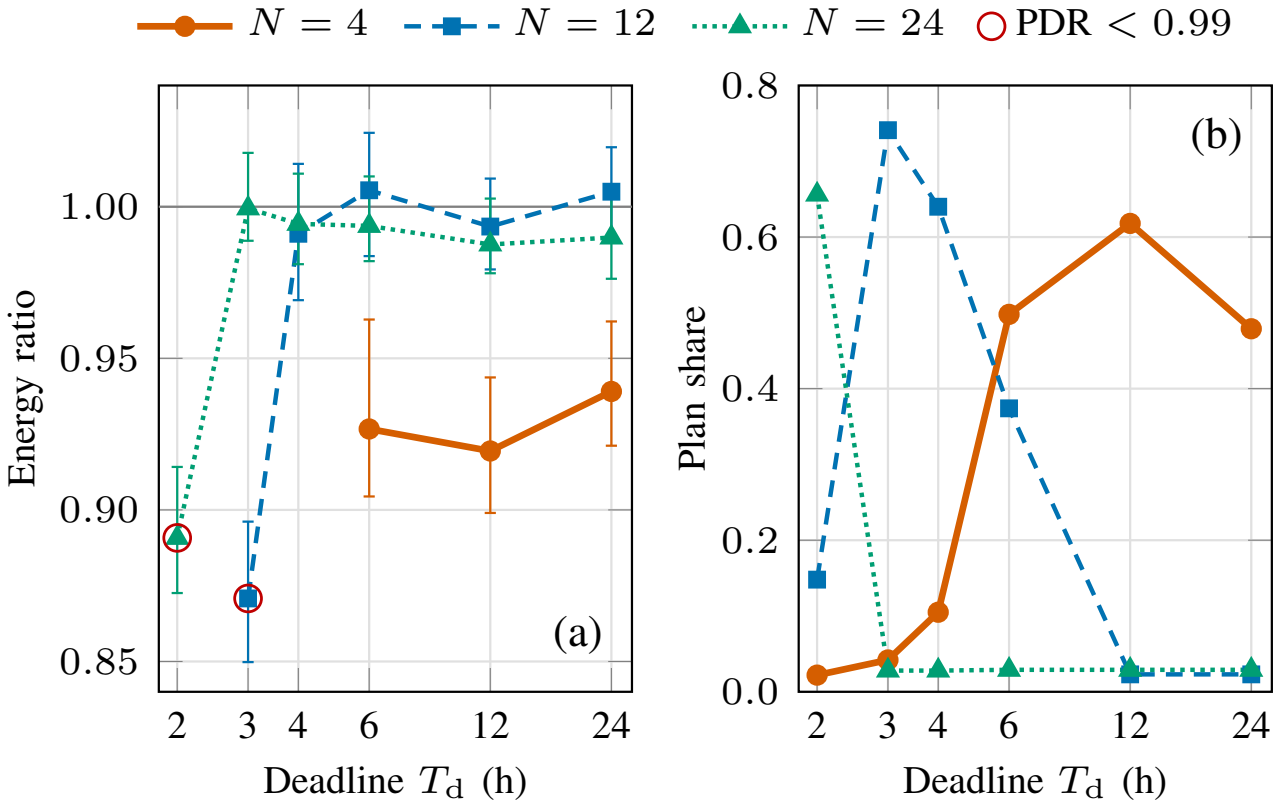
\begin{figure}[t]
\centering
\resizebox{\columnwidth}{!}{\pgfplotsset{
  dN4/.style={cAgent, very thick, mark=*, mark size=1.3pt, mark options={solid}},
  dN12/.style={cGated, thick, densely dashed, mark=square*, mark size=1.2pt, mark options={solid}},
  dN24/.style={cDetect, thick, densely dotted, mark=triangle*, mark size=1.7pt, mark options={solid}},
}
\begin{tikzpicture}
\begin{groupplot}[group style={group size=2 by 1, horizontal sep=1.05cm},
  width=0.515\columnwidth, height=5.4cm,
  xmode=log, log basis x=2, xmin=1.8, xmax=27,
  xtick={2,3,4,6,12,24}, xticklabels={2,3,4,6,12,24},
  xlabel={Deadline $T_{\mathrm{d}}$ (h)}, xlabel style={yshift=2pt}, grid=major,
  unbounded coords=jump]
\nextgroupplot[ymin=0.84, ymax=1.04, ytick={0.85,0.9,0.95,1}, ylabel={Energy ratio},
  ylabel style={yshift=-4pt},
  yticklabel style={/pgf/number format/.cd, fixed, fixed zerofill, precision=2},
  legend columns=4, legend cell align=left,
  legend style={at={(1.12,1.03)}, anchor=south, draw=none, fill=none,
    /tikz/every even column/.append style={column sep=4pt}}]
\addplot[black!50, thin, forget plot] coordinates {(1.8,1) (27,1)};
\addplot[dN4, ebar] table[x=Td, y=ratio, y error plus expr=\thisrow{hi}-\thisrow{ratio},
  y error minus expr=\thisrow{ratio}-\thisrow{lo}] {data/fig5_dl_N4.dat};
\addlegendentry{$N=4$}
\addplot[dN12, ebar] table[x=Td, y=ratio, y error plus expr=\thisrow{hi}-\thisrow{ratio},
  y error minus expr=\thisrow{ratio}-\thisrow{lo}] {data/fig5_dl_N12.dat};
\addlegendentry{$N=12$}
\addplot[dN24, ebar] table[x=Td, y=ratio, y error plus expr=\thisrow{hi}-\thisrow{ratio},
  y error minus expr=\thisrow{ratio}-\thisrow{lo}] {data/fig5_dl_N24.dat};
\addlegendentry{$N=24$}
\addlegendimage{lowpdr}\addlegendentry{PDR${}<0.99$}
\addplot[lowpdr, forget plot] table[x=Td, y expr={\thisrow{pdr}<0.99 ? \thisrow{ratio} : nan}] {data/fig5_dl_N4.dat};
\addplot[lowpdr, forget plot] table[x=Td, y expr={\thisrow{pdr}<0.99 ? \thisrow{ratio} : nan}] {data/fig5_dl_N12.dat};
\addplot[lowpdr, forget plot] table[x=Td, y expr={\thisrow{pdr}<0.99 ? \thisrow{ratio} : nan}] {data/fig5_dl_N24.dat};
\node[anchor=south east, font=\footnotesize] at (rel axis cs:0.98,0.03) {(a)};
\nextgroupplot[ymin=0, ymax=0.8, ytick={0,0.2,0.4,0.6,0.8}, ylabel={Plan share},
  ylabel style={yshift=-4pt},
  yticklabel style={/pgf/number format/.cd, fixed, fixed zerofill, precision=1}]
\addplot[dN4] table[x=Td, y=full] {data/fig5_dl_N4.dat};
\addplot[dN12] table[x=Td, y=full] {data/fig5_dl_N12.dat};
\addplot[dN24] table[x=Td, y=full] {data/fig5_dl_N24.dat};
\node[anchor=north east, font=\footnotesize] at (rel axis cs:0.98,0.98) {(b)};
\end{groupplot}
\end{tikzpicture}}
\caption{Effect of the delivery deadline $T_{\mathrm{d}}$. (a) Ratio of the agent's energy to that of the best benchmark at the agent's latency, with 95\% intervals, left out where no family delivers 99\% of the messages. (b) Share of contacts at which the agent ships a plan.}
\label{fig:deadline}
\end{figure}

\subsection{Delivery Deadline}\label{sec:res_dl}
The deadline $T_{\mathrm{d}}$ bounds how long a terminal may defer, and Fig.~\ref{fig:deadline} varies it at the default price $\mu$. With four satellites, no family delivers 99\% of the messages within 4~h, and the ratio starts at 6~h.

A deadline longer than the gaps between strong windows changes little. The price $\mu$ already makes long waits costly, and the agent keeps its lead of 6--8\% with four satellites and stays level with the best benchmark with 12 and 24.

As the deadline approaches, these gaps are the last window before it becomes the last chance, whatever its peak. A threshold treats it like any window with the same peak, whereas the plan weighs it by the time left, and the agent ships plans at most contacts even with 12 and 24 satellites, where it otherwise ships rules. At the tightest deadline at which the rules stay reliable, it needs 11--13\% less energy than the best benchmark but delivers only 98\% of the messages. The cost~\eqref{eq:cost} prices delay, but not a missed deadline, and ATLAS-rules loses messages there as well. Near the edge of feasibility, part of the gain is thus bought with reliability, and the cost needs a price for a miss.

\subsection{Adaptation Without Tuning}\label{sec:res_adapt}
\emph{No tuned rule fits every terminal.} In Fig.~\ref{fig:maps}(b), beacon-triggered access needs no forecast and stays flat, whereas pass selection and gated listening rise, as they forecast at a position that a fast terminal has left. Up to 120~km/h, this error stays small, and even ATLAS-noM matches the best benchmark. At higher speeds, ATLAS-noM loses messages, and gated listening stays reliable only by listening in more windows for weaker beacons. The plan also listens more widely, earlier, and more often for any beacon, showing a satellite in view of the terminal, unlike a trigger judged at a stale position. It still skips windows that a strong one soon follows. The agent needs 7--9\% less energy than the best benchmark at maximum speeds of 240 and 480~km/h and far less at 960~km/h, where only blind and beacon-triggered access stay reliable.

The rule tuned once loses messages at these speeds. Without blockage, it listens only when transmitting at peaks, and the agent uses up to 18\% less energy at nearly equal latency. Among the blockage and speed errors in the agent's memory, only overestimating blockage increases energy consumption for the same reason. Tripling the duty cycle $D$ to guard against clock drift keeps the agent at least on par with the best benchmark. In a mixed population at $N=12$ and 24, one rule must serve three equally sized groups: static terminals in the open that need only transmit at peaks, default terminals that need a beacon to detect blockage, and vehicular terminals at up to 240~km/h with $p_{\mathrm{bl}}=0.5$ and less accurate forecasts. The agent uses 9\% less energy than the best common rule and, for vehicular terminals, 3\% less than rules tuned per class.

\subsection{Offered Load}\label{sec:res_load}
\emph{Contention must be priced.} Terminals in the same region see the same satellites almost simultaneously. Rules that wait for strong passes concentrate the backlog in a few slots, leading to packet collisions (Fig.~\ref{fig:maps}(c)).
As the load grows, the best benchmark shifts from a strict trigger at strong passes to accepting any beacon at every pass, spreading the backlog. By pricing collisions through~\eqref{eq:psi}, the agent follows the same trend and, using only rules, stays within a few percent of the best benchmark up to 150 messages per hour. In contrast, the rule tuned once and ATLAS-noC continue to favour strong peaks and collapse.
Beyond this load, collisions increase the backlog at the next pass. This feedback is missing from~\eqref{eq:psi}, which accounts only for new arrivals. The agent collapses in some runs and eventually in all, whereas blind access maintains delivery by spreading transmission attempts through random backoffs.

\section{Conclusion}
The energy savings from multi-pass planning depend on whether a terminal can defer transmission to a more favourable satellite pass. This flexibility is particularly valuable under sparse coverage, blockage, and high mobility, where pass quality varies considerably and beacons help resolve link uncertainty. In dense constellations, frequent transmission opportunities leave little room to improve on tuned access rules. By adapting the strategy to each terminal, ATLAS exploits these differences without requiring deployment-specific tuning. Its advantage diminishes under stringent latency constraints and heavy traffic. A tight delivery deadline makes plans more attractive, but the planner then trades some reliability for energy, since its cost prices delay and not a missed deadline. In particular, connectivity loss under congestion highlights the need to account for contention when coordinating access across terminals. 

\bibliographystyle{IEEEtran}
\bibliography{refs}

\begin{thebibliography}{10}
\providecommand{\url}[1]{#1}
\csname url@samestyle\endcsname
\providecommand{\newblock}{\relax}
\providecommand{\bibinfo}[2]{#2}
\providecommand{\BIBentrySTDinterwordspacing}{\spaceskip=0pt\relax}
\providecommand{\BIBentryALTinterwordstretchfactor}{4}
\providecommand{\BIBentryALTinterwordspacing}{\spaceskip=\fontdimen2\font plus
\BIBentryALTinterwordstretchfactor\fontdimen3\font minus
  \fontdimen4\font\relax}
\providecommand{\BIBforeignlanguage}[2]{{%
\expandafter\ifx\csname l@#1\endcsname\relax
\typeout{** WARNING: IEEEtran.bst: No hyphenation pattern has been}%
\typeout{** loaded for the language `#1'. Using the pattern for}%
\typeout{** the default language instead.}%
\else
\language=\csname l@#1\endcsname
\fi
#2}}
\providecommand{\BIBdecl}{\relax}
\BIBdecl

\bibitem{centenaro2021survey}
M.~Centenaro \emph{et~al.}, ``A survey on technologies, standards and open
  challenges in satellite {IoT},'' \emph{IEEE Commun. Surveys Tuts.}, vol.~23,
  no.~3, pp. 1693--1720, 3rd~Quart., 2021.

\bibitem{le2025survey}
T.~T.~T. Le \emph{et~al.}, ``A survey on random access protocols in
  direct-access {LEO} satellite-based {IoT} communication,'' \emph{IEEE Commun.
  Surveys Tuts.}, vol.~27, no.~1, pp. 426--462, Feb. 2025.

\bibitem{lorawan104}
\emph{{TS001-1.0.4 LoRaWAN L2 1.0.4} Specification}, {LoRa Alliance}, Fremont,
  CA, USA, Oct. 2020.

\bibitem{shenoy2024cosmac}
J.~Shenoy \emph{et~al.}, ``{CosMAC}: Constellation-aware medium access and
  scheduling for {IoT} satellites,'' in \emph{Proc. 30th Annu. Int. Conf.
  Mobile Comput. Netw. (ACM MobiCom)}, Washington, DC, USA, Nov. 2024, pp.
  724--739.

\bibitem{3gpp36763}
{3GPP}, ``Study on narrow-band {Internet of Things (NB-IoT)}/enhanced machine
  type communication {(eMTC)} support for non-terrestrial networks {(NTN)},''
  3rd Generation Partnership Project, TR 36.763, V17.0.0, Jun. 2021.

\bibitem{afhamisis2022salsa}
M.~Afhamisis and M.~R. Palattella, ``{SALSA}: A scheduling algorithm for {LoRa}
  to {LEO} satellites,'' \emph{IEEE Access}, vol.~10, pp. 11\,608--11\,615,
  2022.

\bibitem{kinman2023scheduling}
G.~Kinman, {\v{Z}}.~{\v{Z}}ili{\'c}, and D.~Purnell, ``Scheduling sparse {LEO}
  satellite transmissions for remote water level monitoring,'' \emph{Sensors},
  vol.~23, no.~12, Jun. 2023, {Art. no.} 5581.

\bibitem{alvarez2022uplink}
G.~{\'A}lvarez \emph{et~al.}, ``Uplink transmission policies for {LoRa}-based
  direct-to-satellite {IoT},'' \emph{IEEE Access}, vol.~10, pp.
  72\,687--72\,701, 2022.

\bibitem{fontaine2026agentic}
J.~Fontaine \emph{et~al.}, ``Agentic {RF} intelligence: Multi-timescale {6G}
  sensing and reasoning with on-device foundation models,'' to be presented at
  the NeurIPS Workshop On-Device Intell., 2026, arXiv:2610.03139.

\bibitem{alnoman2026iris}
A.~{Al Noman} \emph{et~al.}, ``{IRIS}: Intelligent random access with
  integrated shared learning for decentralized {LEO} direct-to-satellite
  uplinks,'' 2026, arXiv:2611.07201.

\bibitem{jalali2026feeding}
J.~Jalali \emph{et~al.}, ``Feeding back only what the orbit cannot predict:
  Ephemeris-aided learned {CSI} feedback for {LEO} satellite downlinks,''
  \href{https://arxiv.org/abs/2612.14136}{arXiv:2612.14136}, Dec. 2026.

\bibitem{rp002}
\emph{{RP002-1.0.3 LoRaWAN} Regional Parameters}, {LoRa Alliance}, Fremont, CA,
  USA, May 2021.

\bibitem{sx1276}
\emph{{SX1276/77/78/79} 137~{MHz} to 1020~{MHz} Low Power Long Range
  Transceiver, Datasheet Rev. 7}, Semtech Corporation, Camarillo, CA, USA, May
  2020.

\bibitem{ullah2024doppler}
M.~{Asad Ullah} \emph{et~al.}, ``Understanding the limits of {LoRa}
  direct-to-satellite: The {Doppler} perspectives,'' \emph{IEEE Open J. Commun.
  Soc.}, vol.~5, pp. 51--63, 2024.

\bibitem{lutz1991land}
E.~Lutz \emph{et~al.}, ``The land mobile satellite communication
  channel---recording, statistics, and channel model,'' \emph{IEEE Trans. Veh.
  Technol.}, vol.~40, no.~2, pp. 375--386, May 1991.

\bibitem{bor2016lora}
M.~C. Bor \emph{et~al.}, ``Do {LoRa} low-power wide-area networks scale?'' in
  \emph{Proc. 19th ACM Int. Conf. Model., Anal. Simul. Wireless Mobile Syst.
  (MSWiM)}, Malta, Nov. 2016, pp. 59--67.

\end{thebibliography}

\end{document}